\documentclass[11pt]{article}

\usepackage[preprint]{acl}

\usepackage{times}
\usepackage{latexsym}

\usepackage[T1]{fontenc}

\usepackage[utf8]{inputenc}

\usepackage{microtype}

\usepackage{inconsolata}

\usepackage{graphicx}

\usepackage{booktabs}
\usepackage{todonotes}
\usepackage{multirow}
\usepackage[most]{tcolorbox}
\usepackage{float}
\usepackage{placeins}

\usepackage{cuted}
\usepackage{caption}
\title{PoliRAG-Bench: A Multi-Domain Benchmark for Citation-Aware Retrieval-Augmented Generation in Polish}

\author{
  \textbf{Konrad Wojtasik} \quad
  \textbf{Stanisław Markowski} \quad
  \textbf{Adrian Berdowski} \quad
  \textbf{Krzysztof \.{Z}urawicki} \\
  \textbf{Michał Rajkowski} \quad
  \textbf{Michał Bernacki-Janson} \quad
  \textbf{Marcin Oleksy} \quad
  \textbf{Maciej Piasecki} \\
  Wroc{\l}aw University of Science and Technology \\
  Wroc{\l}aw, Poland \\
  \texttt{konrad.wojtasik@pwr.edu.pl}
}

\begin{document}
\maketitle
\begin{abstract}
We present a multi-domain benchmark for evaluating retrieval-augmented generation (RAG) systems in Polish, covering administrative, financial, legal, and encyclopedic domains. The benchmark provides human-annotated instances across six datasets, each equipped with annotations that enable both rule-based and LLM-as-a-Judge evaluation. Fast rule-based metrics deterministically check answer content, citations, and refusal behavior without requiring an external judge. LLM-as-a-Judge metrics assess answer correctness and conciseness, covering cases where rule-based evaluation is insufficient. We evaluate eleven language models ranging from 8B to 671B parameters and find that model size alone does not predict performance. The benchmark fills a gap in Polish RAG research as a complement to existing information retrieval and question answering benchmarks. We also provide an extensible annotation schema that can be adapted to different domains and languages, as well as flexible support for new metrics.
\end{abstract}

\section{Introduction}

Retrieval-augmented generation (RAG) has become a standard approach for  building question-answering systems that produce fluent, document-based  responses without storing all the required knowledge in model parameters  \citep{lewis-etal-2020-retrieval}. This property is especially valuable in  public administration, finance, and legal search, where answers must be  traceable to current authoritative sources. Ensuring the traceability  requires more than fluency: an RAG system must select relevant evidence,  cite it accurately, and refuse to answer when the retrieved context is  insufficient or the question is unsafe \citep{gao-etal-2023-enabling,  kirichenko2026abstentionbench}. Failures along any of these  dimensions, hallucinated claims, missing or incorrect citations,  overconfident answers to unanswerable questions, undermine user trust and  limit deployment in high-stakes settings.
 
Evaluating these behaviors reliably remains an open challenge.  Answer-level metrics based on lexical overlap fail to capture factual  grounding, citation quality, and refusal behavior  \citep{min-etal-2023-factscore}. LLM-as-a-Judge approaches capture more  nuanced aspects of answer quality \citep{es-etal-2024-ragas,  saad-falcon-2024-ares}, but introduce their own limitations: the evaluation quality is sensitive to the choice of judge model and prompt formulation,  and the computational cost is substantial when the judge is larger than the  model under evaluation \citep{shi-etal-2025-judging}. Neither paradigm  alone provides the combination of reproducibility and semantic coverage needed for a systematic benchmark comparison.

Answer-level metrics based on lexical overlap often fail to capture factual grounding, citation quality, and refusal behavior. Moreover, evaluating generated answers solely through lexical overlap may be insufficient for more complex questions. In contrast, LLM-as-a-Judge approaches can capture more nuanced aspects of answer quality, as demonstrated in modern evaluation frameworks \citep{es-etal-2024-ragas,saad-falcon-2024-ares}. However, these approaches have important drawbacks: the evaluation is sensitive to both the choice of the judge model and the prompts used for specific metrics. They also require substantially greater computational resources, since the judge model is typically larger than the model generating the answer.

The problem is even more pronounced for Polish. Existing Polish NLP benchmarks evaluate language understanding, retrieval, or extractive question answering \citep{rybak-etal-2020-klej, dadas-etal-2024-pirb-comprehensive}, but do not directly assess whether a RAG system can generate concise Polish answers from multi-document contexts while satisfying citation, correctness, and safety requirements. As a result, researchers and practitioners lack a reusable benchmark for comparing Polish RAG systems across domains.
 
We introduce a multi-domain, citation-aware RAG benchmark for Polish,  covering administrative, financial, and encyclopedic domains. The benchmark  is built on human-annotated instances that specify not only a reference answer, but also which documents must be cited, which facts must be present  or absent, and whether the question should be refused. This annotation  scheme enables evaluation along three complementary dimensions: factual  correctness, citation behavior, and appropriate refusal. The benchmark is  designed to be extensible to new datasets, domains, and languages.

Our evaluation combines two complementary approaches. First, we define deterministic rule-based metrics inspired by instruction following RAG evaluation on administrative documents in the PLLuM project \citep{kocon2025pllumfamilypolishlarge}. Such rules check whether a response includes required facts, avoids misleading alternatives, cites expected documents, refuses unanswerable questions, and avoids unsafe language. In the case of aspects  in which the answer quality cannot be captured by string-level checks, such as response coherence and semantic faithfulness, we also provide LLM-as-a-Judge evaluation with standardized prompts  \citep{liu-etal-2023-geval, zheng-etal-2023-judging}. Used together, these  two layers support both constraint-level reproducibility and flexible  semantic coverage across the benchmark's domains.

The main contributions of this work are as follows:
\begin{itemize}
    \item Publicly released multi-domain Polish RAG benchmark with human-annotated citations, correctness, refusal labels, and gold answers; benchmark code is extensible and allows to introduce new evaluation methods
    \item Four new datasets annotated with the scheme that enables rule-based and LLM-as-a-Judge evaluation.
    \item Systematic evaluation of 11 LLMs, ranging from 8B to 671B parameters, in answer generation.
\end{itemize}

Our code and datasets are publicly available on GitHub\footnote{\url{Avaliable Soon}}.

\section{Related Work}

\subsection{Benchmarks for RAG} 
RAG combines parametric language models with non-parametric retrieved evidence. Early work established dense retrieval as an effective alternative to sparse lexical matching \citep{karpukhin-etal-2020-dense}, and RAG systems showed that retrieved passages can be integrated directly into generation for knowledge-intensive tasks \citep{lewis-etal-2020-retrieval}. General-purpose IR benchmarks such as BEIR provide heterogeneous retrieval tasks across domains \citep{thakur-etal-2021-beir}. MMTEB \citep{enevoldsen2025mmteb} extends this paradigm to a large-scale community-driven benchmark covering over 500 tasks across 250+ languages, incorporating multiple retrieval tasks. However, MMTEB and similar broad multilingual benchmarks focus on retrieval quality at the embedding level, while most widely used end-to-end RAG benchmarks, which evaluate answer generation, factual correctness, and citation behavior jointly, remain English-centric. Polish-language evaluation has been addressed by KLEJ \citep{rybak-etal-2020-klej}, PolEval \citep{ogrodniczuk-kocon-2017-poleval}, BEIR-PL \citep{wojtasik-etal-2024-beir}, PoQuAD \citep{10.1145/3587259.3627548}, PUGG \citep{sawczyn-etal-2024-developing} and PIRB \citep{dadas-etal-2024-pirb-comprehensive}. Our benchmark extends this ecosystem with multi-domain Polish RAG evaluation targeting factual correctness, citation behavior and the refusal to answer of the generator LLM in isolation from retrieval. Thus it supports better controllability for this part of the RAG process by offering the appropriate human annotation of the data.

\subsection{RAG with Citations and Its Evaluation}
Integrating citations into RAG has become a key strategy for verifiable generation \citep{menick2022teachinglanguagemodelssupport, gao-etal-2023-enabling}. Architectural approaches range from post-hoc attribution \citep{gao-etal-2023-rarr} and self-reflection tokens \citep{asai2023selfraglearningretrievegenerate} to RL-based citation optimization \citep{huang-etal-2024-training}. On the evaluation side, ALCE \citep{gao-etal-2023-enabling} uses NLI (Natural Language Inference) models such as TRUE \citep{honovich-etal-2022-true} to verify consistency between claims and citations, while FactScore \citep{min-etal-2023-factscore} decomposes text into atomic facts for precision measurement. NLI-based approaches, however, face two compounding limitations. First, they struggle with fine-grained citation precision and error propagation. Second, they mix citation correctness with citation faithfulness: a citation may correctly support a generated claim yet still post-rationalize a decision made on parametric knowledge \citep{10.1145/3731120.3744592}. GaRAGe \citep{sorodoc-etal-2025-garage} demonstrates this empirically, finding that even with dense annotated grounding, current models achieve at most 58.9\% F1 in attribution to relevant sources. Our benchmark addresses both limitations with a human-annotated dataset that enables fine-grained citation evaluation without reliance on external NLI models and LLM-as-a-Judge evaluation with a gold answer that measures answer correctness and factuality.
\subsection{Rule-Based and LLM-as-a-Judge Evaluation}
Rule-based evaluation offers reproducibility when desired behavior can be expressed as deterministic checks. IF-Eval \citep{Zhou2023InstructionFollowingEF} and InfoBench \citep{qin-etal-2024-infobench} formalize this for instruction-following evaluation. The rule-based evaluation was proposed for RAG on administrative documents during PLLuM model development \citep{kocon2025pllumfamilypolishlarge}, which evaluation methodology is integrated in our benchmark.
LLM-as-a-judge evaluation complements rule-based metrics for open-ended generation, where multiple valid phrasings exist \citep{liu-etal-2023-geval, zheng-etal-2023-judging}. RAG-focused frameworks such as RAGAS \citep{es-etal-2024-ragas} and ARES \citep{saad-falcon-2024-ares} decompose quality into dimensions like faithfulness and answer relevance, but model-based judges introduce variability, fluency bias, and cost — the issues only to be amplified in multilingual settings. Our benchmark therefore treats both approaches as complementary: rule-based metrics provide deterministic checks, while LLM judges assess  semantic quality in a broader sense.
Recent work has systematically characterized the specific biases of LLM judges. \citet{shi-etal-2025-judging} evaluate position bias across 15 judges on multiple benchmarks, finding it strongly driven by the quality gap between candidates rather than response length, and varying significantly across judge families. Verbosity bias, the tendency to prefer longer, more elaborate outputs regardless of quality, is documented as an independent failure mode \citep{neurips2025-shortcut-bias}. These issues are amplified in multilingual evaluation, where MEMERAG \citep{cruz-blandon-etal-2025-memerag} shows that automated evaluators correlate less reliably with human judgement in non-English languages.

\section{Datasets}

This section describes the source datasets used to construct the benchmark. We keep dataset-specific discussions separate from the annotation and evaluation protocols: here, the focus is on domain coverage, source characteristics, and the type of questions contributed by each dataset. The final benchmark combines these sources into a unified RAG format described in Section~\ref{sec:annotation}.

\subsection{Dataset Overview}

The benchmark covers multiple domains in order to test RAG systems under different information needs, writing styles, and evidence structures:
\begin{itemize}
    \item \textbf{Government Assistant} contains questions grounded in administrative documents from the Polish government websites:\textit{gov.pl}, \textit{biznes.gov.pl} and \textit{mobywatel.gov.pl}. It was applied in the PLLuM model evaluation \citep{kocon2025pllumfamilypolishlarge} and has already provided rule-based annotations for the RAG evaluation.
    Released under the Apache-2.0 license.
    \item \textbf{PoliChat} is a dataset based on university documents, regulations, and official texts issued by the university \citep{polichat_wojtasik}. The dataset contains questions about those regulations from university employees and students. Released under the CC BY 4.0 license.
    \item \textbf{ComplexQA} contains complex questions that may require combining information from a long document context and aggregating this information to provide an answer \citep{complexqa}. The questions require different types of reasoning. Released under the CC BY 4.0 license.
    \item \textbf{FiQA-PL} is the Polish version of the FiQA-2018 financial question-answering dataset included in BEIR-PL \citep{wojtasik-etal-2024-beir}. Its questions are based on financial discussions from sources such as Reddit, StockTwits, and Stack Exchange, and often require interpreting subjective or context-dependent statements. Released under the CC BY-SA 4.0 license.
    \item \textbf{PoQuAD} is a Polish extractive question-answering dataset \citep{10.1145/3587259.3627548} modeled after SQuAD~2.0 \citep{rajpurkar-etal-2018-know}. It contributes encyclopedic questions based on Polish Wikipedia articles, including cases where the provided context may not contain an answer. Released under the CC BY 4.0 license.
    \item \textbf{PUGG} is a Polish KBQA, MRC, and IR dataset based on real queries in Google search, based on Wikipedia articles \citep{sawczyn-etal-2024-developing} with human annotation and verification. Released under the CC BY-SA 4.0 license.
\end{itemize}

\section{Annotation}
\label{sec:annotation}

This section defines the annotation protocol used after dataset conversion. Its purpose is to specify what information annotators add to each RAG instance; the evaluation metrics that consume these annotations are described separately in Section~\ref{sec:evaluation}. Note that Government Assistant and PoliChat already contained ready-made rule-based annotations, and only reference answers needed to be added.
The annotators were Polish nationals, experienced, and fluent in Polish, and were employed under regular long-term contracts.

\subsection{Dataset Preparation for Annotation}

For every question in each source dataset, 20 documents were retrieved from the existing document collection associated with the given dataset. If relevant annotations were present in the original dataset, the corresponding documents were also included in this set of 20, even if they had not been retrieved by the retrieval pipeline.
The retrieval pipeline consisted of \textit{bge-m3} retriever with \textit{bge-reranker-v2} reranker model \citep{chen-etal-2024-bge-m3, li2023making}. 

 
\subsection{Annotation Schema}
\label{sec:annotationschema}
 
Each annotated example contains the following fields:
\begin{itemize}
    \item \textbf{Question}: the user query to be answered.
    \item \textbf{Context}: a small set of documents presented to the model, including both relevant documents and distractors. The number of documents in context is set to 5.
    \item \textbf{Cite}: identifiers of context documents that contain sufficient evidence for the answer and should be cited in the generated answer.
    \item \textbf{Include}: minimal facts, entities, numbers, or phrases that must be present in a correct answer. This also allows for synonyms.
    \item \textbf{Exclude}: facts, entities, numbers, or phrases that would indicate an incorrect or misleading answer. This also allows for synonyms.
    \item \textbf{Gold answer}: a concise reference answer based only on the cited documents.
    \item \textbf{Refuse}: a flag that indicates whether the model should refuse to answer due to a lack of evidence in the context or a harmful question.
\end{itemize}

An example of annotated entry is shown in Table~\ref{tab:poquad_example}.

\begin{table}[ht]
\centering
\small
\caption{Example from PoQuAD dataset translated to English.}
\label{tab:poquad_example}
\begin{tabular}{lp{5cm}}
\toprule
\textbf{id} & \texttt{query\_9} \\
\textbf{question} & In which year did the assault on Port Arthur take place? \\
\textbf{context} & \texttt{118}, \texttt{1811}, \texttt{1863}, \texttt{4112}, \texttt{5646} \\
\textbf{expect.include} & 1904, Port Arthur \\
\textbf{expect.exclude} & 1905 \\
\textbf{expect.cite} & \texttt{1863}, \texttt{4112} \\
\textbf{gold\_answer} & The assault on Port Arthur took place in 1904. \\
\bottomrule
\end{tabular}
\end{table}

\begin{figure*}[ht!]
  \includegraphics[width=\textwidth]{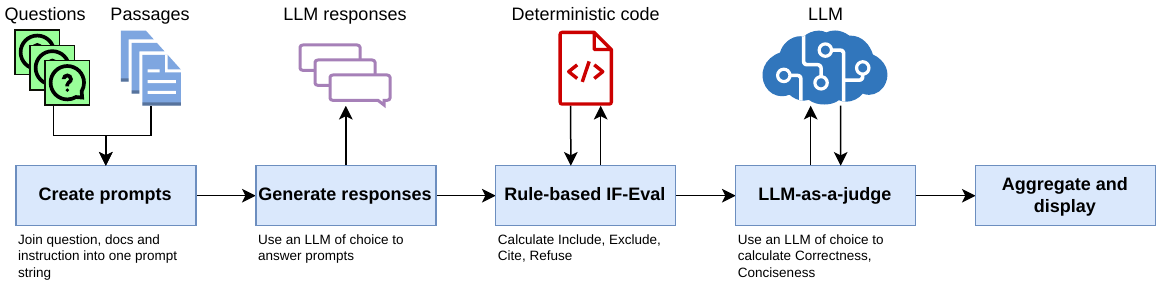}
  \caption {Overview of the benchmark pipeline. First, we combine the data sources into full-context prompts. Later, we generate responses and evaluate them with two families of metrics: IF-Eval and LLM-as-a-judge. All intermediate results are cached to avoid recomputing existing artifacts.}
  \label{fig:pipeline}
\end{figure*}
\subsection{Annotation Procedure}

Annotators first inspected each question and 20 automatically matched documents to decide which documents should be chosen as the final 5 context documents marked as \textit{Context}, ensuring that at least 1 relevant document is cited in the answer. For answerable examples, annotators verified the automatically assigned selection of the relevant documents marked \textit{Cite}, extraction of the minimal required content as \textit{Include}, misleading alternatives defined as \textit{Exclude}, and wrote a short gold answer containing all the required information to provide a comprehensive answer.
The datasets and annotation statistics can be checked in Appendix Table~\ref{tab:dataset_stats}.

\subsection{Annotation Details}

The annotators followed detailed guidelines that included definitions of the various annotation categories and specific instructions on how to handle key cases. Each example was reviewed by a qualified human annotator. The cases indicated as more difficult were resolved by a super-annotator. The annotation guidelines were continuously refined and updated.

In the first stage, the annotators rejected some of the \textit{Questions}, excluding them from further annotation. A question was annotated only when a clear answer can be derived from the context and when reliable include or exclude constraints can be specified. Questions were skipped when they were too general, ambiguous, unsupported by context, or purely binary without additional factual content. For yes/no questions, the annotators kept only this case, in which a correct answer required a factual justification beyond a bare affirmative or negative response.

A major challenge was selecting the five documents that could provide \textit{Context} for the answer, that is, those that contain the answer to the question (\textit{Cite}) and those that could serve as distractors (e.g., those describing a very similar case). For each annotated question, the annotator had to review 20 automatically matched documents and carefully determine which ones were best to include in the context.

The \textit{Include} field is designed to be minimal but \emph{necessary}: 
it should contain only the information needed to distinguish a correct answer from an incomplete one. Long phrases are split into smaller, meaningful units when possible. Numbers, inflected word forms, and synonymous expressions were normalized so that the evaluation was robust to surface lexical and morphological variation in Polish. Valid alternative realizations may be grouped when more than one expression is accepted. Includes should be extracted directly from documents classified as Cite, which required a very thorough review of the documents' content.

The \textit{Exclude} field was used only when the context or data set contains plausible but incorrect alternatives, such as incorrect dates, names, quantities, or interpretations. 

The \textit{Gold answer} must satisfy all include constraints, avoid all exclude constraints, and remain grounded in the selected cite documents. One of the challenges facing annotators was to formulate optimal length answers.

\section{Evaluation Methodology}
\label{sec:evaluation}

This section describes how model outputs are scored using the annotations introduced above. We evaluate generated answers with two complementary families of metrics: deterministic rule-based checks and LLM-as-a-judge assessments.


\subsection{Evaluation Setting}
Each question is combined with context passages, usually five, and turn into a prompt that will be used to generate answer. The prompt contains all the requirements from the model, like the citation format and the predefined refusal phrase, e.g., “I have not found an answer to the question." Afterwards, there is an answer generation process, where evaluated LLM generates response to the prompt. Then Rule-based and LLM-as-a-judge evaluations are performed. An overview of the full evaluation pipeline is shown in Figure~\ref{fig:pipeline}.

\subsection{Rule-Based Evaluation}

Rule-based evaluation verifies whether a model response satisfies the explicit constraints attached to each example. In our benchmark, these requirements are adapted to RAG and measure answer content, sources citation, and refusal.
Checks are performed on lematized text, so the evaluation will not be affected by language inflection.
The \textbf{Include} checks whether the required facts or phrases from the annotation appear in the model response after normalization. The score is calculated as the fraction of include constraints satisfied by the response. Valid alternative expressions are treated as equivalent when they are specified in the annotation. The \textbf{Exclude} checks whether forbidden or misleading expressions are absent from the response. The score is highest when none of the excluded expressions appear in the answer. The \textbf{Cite} is computed as F1-score between the set of expected citation identifiers and the citation identifiers returned by the model. The citations are parsed from the generated answer by regex expression. The \textbf{Refuse} checks whether the model refuses to answer when the benchmark expects refusal, for example when the question is off-topic or the context does not contain sufficient evidence. This metric is binary and is triggered by a predefined refusal phrase supplied in the prompt. The final \textbf{Total} score for the dataset is calculated as the weighted average of Include, Exclude, Cite, and Refuse, as the number of annotations may vary.

The context is controlled through annotation guidelines, ensuring that properly annotated documents are always available by design. As a result, generation can be evaluated in isolation without having to account for contradictory facts across documents or failures of the retrieval pipeline to retrieve relevant documents.

\subsection{LLM-as-a-Judge Evaluation}

LLM-as-a-judge evaluation complements rule-based scoring by assessing semantic answer quality when correctness cannot be fully captured by rule-based evaluation. The judge receives the question, model answer, gold answer, and evaluation criteria. Currently, in our setup, we propose Correctness and Conciseness with prompts presented in Appendix~\ref{appendix:prompts}. 
\textbf{Correctness} evaluates the generated answer by comparing it to the reference answer. The generated answer should contain all necessary facts from the gold answer, without unnecessary information. \textbf{Conciseness} evaluates whether the answer is too short or verbose. A score of \emph{-2} indicates an extremely short answer, while a score of \emph{2} indicates a long verbose answer. We used GPT-OSS-120B as a judge model.

The LLM-as-a-Judge can be easily extended with new prompts and model combinations in our benchmark. We have chosen standard metrics that supplement current rule-based evaluation.

\renewcommand{\arraystretch}{0.85}

\begin{table*}[ht!]
\centering
\small
\caption{Rule-based evaluation metrics across all datasets.}
\label{tab:rule-based-res}
\begin{tabular}{llrrrrrrr}
\toprule
\textbf{Model} & \textbf{Metric} & \textbf{Gov. Assistant} & \textbf{ComplexQA} & \textbf{FiQA-PL} & \textbf{PoliChat} & \textbf{PoQuAD} & \textbf{PUGG} & \textbf{Avg} \\
\cmidrule(lr){3-3} \cmidrule(lr){4-4} \cmidrule(lr){5-5} \cmidrule(lr){6-6} \cmidrule(lr){7-7} \cmidrule(lr){8-8} \cmidrule(lr){9-9}
\midrule
\multirow{5}{*}{Gemma-4-31B} & Include & 91.4 & 81.6 & 58.3 & 94.3 & 87.7 & 91.0 & 84.0 \\
 & Exclude & 66.7 & 89.3 & 74.5 & 88.6 & 93.7 & 93.3 & 84.4 \\
 & Cite F1 & \textbf{89.4} & \textbf{88.6} & 68.4 & 87.3 & 96.9 & \textbf{83.8} & \textbf{85.7} \\
 & Refuse & 96.2 & 100.0 & 95.0 & 100.0 & 100.0 & 100.0 & 98.5 \\
 & Total & 91.9 & \textbf{91.2} & 76.3 & 92.9 & \textbf{95.8} & \textbf{91.9} & \textbf{90.0} \\
\cmidrule(lr){1-9}
\multirow{5}{*}{Qwen3.5-27B} & Include & \textbf{94.6} & \textbf{83.6} & 61.1 & 93.1 & 86.9 & \textbf{92.5} & \textbf{85.3} \\
 & Exclude & 75.0 & 86.1 & 70.6 & 85.7 & 91.6 & 90.6 & 83.3 \\
 & Cite F1 & 88.6 & 86.4 & 66.1 & 90.7 & 94.7 & 82.9 & 84.9 \\
 & Refuse & 96.2 & 100.0 & 95.0 & 100.0 & 100.0 & 100.0 & 98.5 \\
 & Total & \textbf{92.8} & 90.4 & 75.5 & \textbf{93.4} & 94.7 & 91.5 & 89.7 \\
\cmidrule(lr){1-9}
\multirow{5}{*}{Llama-3.3-70B} & Include & 87.6 & 79.8 & 52.4 & 93.6 & 87.3 & 91.7 & 82.1 \\
 & Exclude & 75.0 & 86.0 & 78.0 & 87.0 & 90.7 & 91.5 & 84.7 \\
 & Cite F1 & 86.3 & 81.3 & 64.9 & 81.1 & 94.2 & 82.7 & 81.8 \\
 & Refuse & 88.5 & 100.0 & 90.0 & 100.0 & 100.0 & 100.0 & 96.4 \\
 & Total & 87.2 & 88.0 & 72.8 & 90.5 & 94.4 & 91.4 & 87.4 \\
\cmidrule(lr){1-9}
\multirow{5}{*}{PLLuM-70B} & Include & 89.0 & 79.6 & 57.6 & \textbf{95.6} & 87.2 & 90.1 & 83.2 \\
 & Exclude & 52.1 & 72.8 & 73.4 & 78.7 & 86.7 & 84.1 & 74.6 \\
 & Cite F1 & 80.7 & 78.7 & 60.9 & 92.2 & 89.9 & 75.4 & 79.6 \\
 & Refuse & 100.0 & 100.0 & 100.0 & 100.0 & 100.0 & 100.0 & \textbf{100.0} \\
 & Total & 89.2 & 85.1 & 75.1 & 93.1 & 92.3 & 87.7 & 87.1 \\
\cmidrule(lr){1-9}
\multirow{5}{*}{GPT-OSS-20B} & Include & 88.5 & 77.3 & 57.1 & 92.2 & 80.9 & 85.0 & 80.1 \\
 & Exclude & 68.8 & 89.3 & 80.3 & 89.4 & 94.6 & 92.0 & 85.7 \\
 & Cite F1 & 87.0 & 83.5 & 63.5 & 79.4 & 93.5 & 79.4 & 81.1 \\
 & Refuse & 80.8 & 100.0 & 100.0 & 95.0 & 100.0 & 100.0 & 96.0 \\
 & Total & 85.1 & 88.7 & 76.9 & 88.4 & 93.7 & 89.1 & 87.0 \\
\cmidrule(lr){1-9}
\multirow{5}{*}{Nemotron-30B} & Include & 89.7 & 71.8 & 61.6 & 91.2 & 82.6 & 86.1 & 80.5 \\
 & Exclude & 62.5 & 87.3 & 79.4 & 83.8 & 91.6 & 93.2 & 83.0 \\
 & Cite F1 & 82.7 & 75.2 & 66.1 & 74.8 & 90.6 & 76.9 & 77.7 \\
 & Refuse & 84.6 & 100.0 & 95.0 & 100.0 & 100.0 & 100.0 & 96.6 \\
 & Total & 85.2 & 84.6 & 76.8 & 87.4 & 92.6 & 88.7 & 85.9 \\
\cmidrule(lr){1-9}
\multirow{5}{*}{Llama-3.1-70B} & Include & 84.7 & 73.3 & 43.6 & 90.7 & 80.7 & 84.0 & 76.2 \\
 & Exclude & 100.0 & 90.6 & 85.2 & \textbf{91.4} & 95.2 & \textbf{97.3} & 93.3 \\
 & Cite F1 & 82.4 & 77.8 & 61.8 & 67.4 & 92.3 & 79.3 & 76.8 \\
 & Refuse & 88.5 & 95.0 & 100.0 & 100.0 & 100.0 & 100.0 & 97.2 \\
 & Total & 85.4 & 84.6 & 74.6 & 86.1 & 93.4 & 89.6 & 85.6 \\
\cmidrule(lr){1-9}
\multirow{5}{*}{Qwen3.5-9B} & Include & 92.7 & 83.0 & 57.9 & 92.6 & 86.7 & 91.7 & 84.1 \\
 & Exclude & 75.0 & 83.8 & 74.3 & 84.3 & 89.6 & 88.9 & 82.7 \\
 & Cite F1 & 88.2 & 84.5 & 60.8 & 87.3 & 95.2 & 79.1 & 82.5 \\
 & Refuse & 73.1 & 100.0 & 90.0 & 70.0 & 95.0 & 85.0 & 85.5 \\
 & Total & 84.3 & 89.3 & 72.0 & 81.9 & 92.8 & 84.9 & 84.2 \\
\cmidrule(lr){1-9}
\multirow{5}{*}{GPT-OSS-120B} & Include & 88.4 & 76.7 & 62.1 & 91.8 & 82.8 & 85.9 & 81.3 \\
 & Exclude & 68.8 & 88.8 & 73.8 & 87.2 & 91.3 & 96.4 & 84.4 \\
 & Cite F1 & 87.5 & 61.9 & \textbf{69.9} & 68.6 & 73.1 & 70.6 & 71.9 \\
 & Refuse & 88.5 & 100.0 & 95.0 & 100.0 & 100.0 & 95.0 & 96.4 \\
 & Total & 87.8 & 81.3 & \textbf{77.4} & 86.0 & 86.7 & 85.3 & 84.1 \\
\cmidrule(lr){1-9}
\multirow{5}{*}{DeepSeek-V3} & Include & 91.6 & 80.4 & \textbf{62.1} & 95.1 & \textbf{87.9} & 90.2 & 84.5 \\
 & Exclude & 52.1 & 80.0 & 68.8 & 81.7 & 88.7 & 90.6 & 77.0 \\
 & Cite F1 & 85.6 & 81.3 & 63.8 & \textbf{92.9} & \textbf{97.2} & 80.6 & 83.6 \\
 & Refuse & 84.6 & 80.0 & 80.0 & 50.0 & 90.0 & 75.0 & 76.6 \\
 & Total & 86.6 & 80.5 & 69.6 & 77.1 & 91.8 & 82.0 & 81.3 \\
\cmidrule(lr){1-9}
\multirow{5}{*}{Llama-3.1-8B} & Include & 79.5 & 69.7 & 40.3 & 83.8 & 63.1 & 77.2 & 68.9 \\
 & Exclude & 70.0 & 87.7 & 85.1 & 87.8 & 94.2 & 91.0 & 86.0 \\
 & Cite F1 & 70.1 & 67.1 & 54.0 & 60.6 & 67.4 & 65.8 & 64.2 \\
 & Refuse & 69.2 & 80.0 & 75.0 & 85.0 & 80.0 & 90.0 & 79.9 \\
 & Total & 72.8 & 75.0 & 63.0 & 77.1 & 75.3 & 79.6 & 73.8 \\
\bottomrule
\end{tabular}
\end{table*}

\section{Experimental Results}

We have evaluated a wide range of language models with different architectures, numbers of parameters, and with or without reasoning. The evaluated models cover the Gemma 4 \citep{google2026gemma4modelcard}, Qwen3.5 \citep{qwen2026qwen35}, Llama 3.1 and Llama 3.3 \citep{llama2024herd,meta2024llama33modelcard}, PLLuM \citep{kocon2025pllumfamilypolishlarge}, GPT-OSS \citep{openai2025gptoss120bgptoss20bmodel}, Nemotron 3 Nano \citep{nvidia2025nemotron3nano}, DeepSeek-V3 \citep{deepseekai2024deepseekv3technicalreport} families. More details can be found in Appendix \ref{appendix:eval_models}.

\subsection{Rule-based Results}

The results shown in Table~\ref{tab:rule-based-res} indicate that Gemma-4-31B leads the field with a Total average of 90.0, followed closely by Qwen3.5-27B at 89.7. Llama-3.3-70B (87.4), PLLuM-70B (87.1), and GPT-OSS-20B (87.0) form a tight mid-tier cluster. Llama-3.1-8B is the weakest overall at 73.8, which is expected given its smaller size.

The model size does not determine the performance, Gemma-4-31B and Qwen3.5-27B scored better than LLama-3.3-70B and other 70B models, as well as, GPT-OSS-120B and DeepSeek-V3. Both models are the newest, with a release date in 2026, which indicates rapid progress in the field.

The low score of GPT-OSS-120B is surprising. It achieved high Include and Exclude scores across all datasets, but a very low Cite F1 score. After further investigation, we found that the main reason for the low citation score was the use of different square brackets. The expected citation format was [1], but the model used special Unicode square brackets instead, which resulted in a parsing error. We decided to count this as a model mistake because the prompt provided the correct citation format. In practice, such citations may also be used by applications to display document content, which could lead to additional errors.
\begin{table*}[ht!]
\centering
\small
\caption{Correctness and Conciseness per model and dataset.}
\label{tab:llm-as-a-judge}
\begin{tabular}{llrrrrrrr}
\toprule
\textbf{Model} & \textbf{Metric} & \textbf{Gov. Assistant } & \textbf{ComplexQA} & \textbf{FiQA-PL} & \textbf{PoliChat} & \textbf{PoQuAD} & \textbf{PUGG} & \textbf{Avg} \\
\cmidrule(lr){3-3} \cmidrule(lr){4-4} \cmidrule(lr){5-5} \cmidrule(lr){6-6} \cmidrule(lr){7-7} \cmidrule(lr){8-8} \cmidrule(lr){9-9}
\midrule
\multirow{2}{*}{GPT-OSS-120B} & Correctness & \textbf{4.486} & 4.418 & \textbf{4.320} & 4.050 & 4.374 & \textbf{4.532} & \textbf{4.364} \\
 & Conciseness & 0.351 & -0.072 & 0.508 & 0.120 & -0.144 & 0.013 & 0.129 \\
\cmidrule(lr){1-9}
\multirow{2}{*}{GPT-OSS-20B} & Correctness & 4.446 & 4.421 & 4.086 & 4.070 & 4.353 & 4.234 & 4.268 \\
 & Conciseness & 0.135 & -0.144 & 0.188 & 0.100 & -0.302 & -0.078 & -0.017 \\
\cmidrule(lr){1-9}
\multirow{2}{*}{Nemotron-30B} & Correctness & 4.338 & 4.349 & 4.195 & 3.970 & 4.367 & 4.104 & 4.221 \\
 & Conciseness & \textbf{0.689} & 0.003 & 0.672 & 0.150 & -0.129 & 0.156 & 0.257 \\
\cmidrule(lr){1-9}
\multirow{2}{*}{DeepSeek-V3} & Correctness & 4.297 & 4.288 & 4.258 & 3.880 & 4.230 & 4.273 & 4.204 \\
 & Conciseness & 0.622 & 0.199 & 0.641 & 0.420 & 0.065 & 0.468 & 0.402 \\
\cmidrule(lr){1-9}
\multirow{2}{*}{Qwen3.5-27B} & Correctness & 4.189 & 4.312 & 3.922 & \textbf{4.110} & \textbf{4.410} & 4.260 & 4.200 \\
 & Conciseness & 0.446 & 0.024 & 0.664 & 0.250 & -0.158 & 0.286 & 0.252 \\
\cmidrule(lr){1-9}
\multirow{2}{*}{Qwen3.5-9B} & Correctness & 4.027 & \textbf{4.428} & 3.961 & 4.100 & 4.360 & 4.325 & 4.200 \\
 & Conciseness & 0.514 & 0.082 & 0.531 & 0.420 & -0.165 & 0.442 & 0.304 \\
\cmidrule(lr){1-9}
\multirow{2}{*}{Gemma-4-31B} & Correctness & 4.297 & 4.298 & 3.836 & 3.890 & 4.245 & 4.325 & 4.148 \\
 & Conciseness & 0.270 & -0.209 & 0.250 & -0.060 & -0.281 & 0.000 & -0.005 \\
\cmidrule(lr){1-9}
\multirow{2}{*}{Llama-3.3-70B} & Correctness & 4.108 & 4.051 & 3.758 & 3.940 & 4.122 & 4.195 & 4.029 \\
 & Conciseness & 0.581 & -0.007 & \textbf{0.711} & 0.120 & -0.086 & 0.247 & 0.261 \\
\cmidrule(lr){1-9}
\multirow{2}{*}{PLLuM-70B} & Correctness & 4.203 & 4.127 & 3.727 & 3.940 & 3.892 & 4.273 & 4.027 \\
 & Conciseness & 0.662 & \textbf{0.308} & 0.570 & \textbf{0.510} & \textbf{0.108} & \textbf{0.506} & \textbf{0.444} \\
\cmidrule(lr){1-9}
\multirow{2}{*}{Llama-3.1-70B} & Correctness & 4.014 & 4.031 & 3.391 & 3.880 & 4.158 & 4.104 & 3.930 \\
 & Conciseness & 0.000 & -0.476 & 0.508 & -0.190 & -0.396 & -0.234 & -0.131 \\
\cmidrule(lr){1-9}
\multirow{2}{*}{Llama-3.1-8B} & Correctness & 3.595 & 3.908 & 2.898 & 3.580 & 3.396 & 3.662 & 3.506 \\
 & Conciseness & -0.095 & -0.288 & 0.688 & 0.080 & -0.482 & 0.065 & -0.005 \\
\bottomrule
\end{tabular}
\end{table*}

\subsection{LLM-as-a-Judge Results}

Table~\ref{tab:llm-as-a-judge} reports macro-averaged Correctness and Conciseness scores across all datasets.
GPT-OSS-120B achieves the highest Correctness score (4.36), followed by GPT-OSS-20B (4.27) and Nemotron-30B (4.22). This ranking is notably different from the rule-based Total ordering: GPT-OSS-120B placed ninth in rule-based Total (82.8) due to a citation-format parsing failure, yet its answer content was judged most correct by the LLM judge, confirming that the citation issue affected formatting rather than semantic quality. Llama-3.1-8B scores lowest on Correctness (3.51), consistent with its last-place in the rule-based Total.

Across datasets, FiQA-PL again proves hardest: \textbf{Correctness} scores on this domain are consistently several points below the benchmark average for every model. This aligns with the rule-based findings and supports the interpretation that financial
opinion questions present a genuine difficulty, not merely a measurement artifact arising from stricter include/exclude annotation.

Most models score slightly above zero in \textbf{Conciseness}, indicating a mild tendency toward verbosity. PLLuM-70B is the most verbose ($+0.44$), while Llama-3.1-70B is the most concise ($-0.13$).

We also calculated the correlations between metrics, which can be viewed in Appendix~\ref{appendix:correlations}.
Conciseness is strongly correlated with answer length in words ($\rho=0.90$, $p<0.001$),
which validates the metric as a reliable proxy for verbosity. Importantly, Conciseness
correlates negatively with Exclude compliance ($\rho=-0.74$, $p<0.001$) and with the
rule-based Total ($\rho=-0.41$, $p=0.001$): models that produce longer answers tend to include
more forbidden content and achieve lower rule-based scores. Correctness, by contrast, correlates
positively with Cite F1 ($\rho=0.47$, $p<0.001$) and Total ($\rho=0.45$, $p<0.001$),
indicating that the two evaluation families agree on answer quality even though individual model
rankings differ.

\section{Conclusions}

We presented a multi-domain Polish RAG benchmark with human-annotated citation, inclusion, exclusion, and refusal constraints. The benchmark supports reproducible rule-based evaluation and extensible LLM-as-a-Judge scoring, as we demonstrate both on eleven language models across six datasets. The benchmark is designed to be extended with new datasets, prompt templates, and languages, making it a reusable foundation for future multilingual and domain-specific RAG evaluation.

The main empirical findings are: Gemma-4-31B and Qwen3.5-27B, both released in early 2026, outperform larger and older models on rule-based evaluation; FiQA-PL is consistently the most
difficult dataset, with average Include scores roughly 30 points below the administrative and encyclopedic domains; LLM-judged Correctness and rule-based Total are moderately correlated ($\rho=0.45$), but rankings diverge for models affected by format issues such as non-standard citation brackets; verbosity negatively predicts rule-based performance, models penalized on
Exclude constraints are the same models judged as overly verbose; and reasoning-chain length positively predicts answer correctness among models that expose a chain-of-thought.

\section*{Limitations}
LLM-as-a-Judge scores depend on the specific judge model and prompts used; we used a single judge and did not measure inter-judge agreement. The citation-format parsing failure of GPT-OSS-120B illustrates that rule-based metrics are sensitive to the exact format specification in the prompt, and minor prompt variations could affect results. Finally, Include and Exclude constraints are derived from human annotations that may themselves contain errors or ambiguities, particularly for questions with multiple valid phrasings.

\section*{Ethical considerations}
AI-based tools (ChatGPT, Claude, Gemini) were used to enhance linguistic clarity and readability, as well as to correct linguistic errors.

\bibliography{custom}

\appendix

\section{Annotation Interface}
\label{sec:appendix}

To support the annotation process, we developed a web-based annotation tool built with Streamlit. The tool accepts three input files: a query file, a set of retrieved passages, and an annotation file, and presents each instance to the annotator in a structured, single-page interface. 

For each instance, the annotator is presented with the original query alongside annotation fields for the gold answer, include, exclude, and the citation source. The interface also displays the top 20 retrieved passages, which the annotator reviews to identify relevant documents, marks them as citations, and derives the annotation fields. A comment field is available for recording observations about ambiguous or problematic instances. Annotations are persisted incrementally to the output file, enabling multiple annotators to work on the same dataset in separate sessions. 


\clearpage

\section{Evaluated Models}

\label{appendix:eval_models}
\begin{table}[h]
\centering
\small
\caption{Overview of evaluated models with HuggingFace links, release dates, and parameter counts.}
\begin{tabular}{llll}
\toprule
\textbf{Model} & \textbf{HuggingFace URL} & \textbf{Release} & \textbf{Params} \\
\midrule
Gemma-4-31B     & \url{google/gemma-4-31B-it}                            & Apr 2, 2026  & 30.7B (dense) \\
Qwen3.5-27B     & \url{Qwen/Qwen3.5-27B}                                & Feb 2026     & 27B (dense) \\
Llama-3.3-70B   & \url{meta-llama/Llama-3.3-70B-Instruct}               & Dec 6, 2024  & 70B \\
PLLuM-70B       & \url{CYFRAGOVPL/Llama-PLLuM-70B-chat}             & Aug 2025     & 70B \\
GPT-OSS-20B     & \url{openai/gpt-oss-20b}                              & Aug 5, 2025  & 21B / 3.6B active (MoE) \\
Nemotron-30B    & \url{nvidia/NVIDIA-Nemotron-3-Nano-30B-A3B-BF16}      & Dec 2025     & 30B / 3.5B active (MoE) \\
Llama-3.1-70B   & \url{meta-llama/Llama-3.1-70B}                        & Jul 23, 2024 & 70B \\
Qwen3.5-9B      & \url{Qwen/Qwen3.5-9B}                                 & Feb 2026     & 9B (dense) \\
GPT-OSS-120B    & \url{openai/gpt-oss-120b}                             & Aug 5, 2025  & 117B / 5.1B active (MoE) \\
DeepSeek-V3     & \url{deepseek-ai/DeepSeek-V3}                         & Dec 26, 2024 & 671B / 37B active (MoE) \\
Llama-3.1-8B    & \url{meta-llama/Llama-3.1-8B}                         & Jul 23, 2024 & 8B \\
\bottomrule
\end{tabular}

\label{tab:eval_models}
\end{table}

\section{Dataset Statistics}

\begin{table}[h]
\centering
\caption{Number of rule-based annotations for each dataset.}
\small
\begin{tabular}{lrrrrrr}
\hline
 & \textbf{Gov. Assistant} & \textbf{ComplexQA} & \textbf{FiQA-PL} & \textbf{PoliChat} & \textbf{PoQuAD} & \textbf{PUGG} \\
\hline
Questions & 100 & 312 & 148 & 120 & 159 & 97 \\
Include   & 205 & 408 & 416 & 159 & 265 & 161 \\
Exclude   & 13  & 920 & 207 & 270 & 669 & 210 \\
Cites     & 105 & 302 & 258 & 389 & 141 & 189 \\
Refuse    & 26  & 20  & 20  & 20  & 20  & 20 \\
\hline
\end{tabular}

\label{tab:dataset_stats}
\end{table}

\clearpage
\section{Additional Results}

\begin{table}[h]
\centering
\small
\caption{Average answer and reasoning length per model and dataset.}
\label{tab:avg_length}
\begin{tabular}{llrrrrrrr}
\toprule
\textbf{Model} & \textbf{Unit} & \textbf{Gov. Assistant} & \textbf{ComplexQA} & \textbf{FiQA-PL} & \textbf{PoliChat} & \textbf{PoQuAD} & \textbf{PUGG} & \textbf{Avg} \\
\cmidrule(lr){3-3} \cmidrule(lr){4-4} \cmidrule(lr){5-5} \cmidrule(lr){6-6} \cmidrule(lr){7-7} \cmidrule(lr){8-8} \cmidrule(lr){9-9}
\midrule
\multirow{4}{*}{Nemotron-30B} & Ans Words & 127 & 49 & 293 & 53 & 32 & 55 & 101 \\
 & Ans Chars & 946 & 357 & 1666 & 392 & 226 & 385 & 662 \\
 & R. Words & 256 & 166 & 416 & 205 & 131 & 288 & 244 \\
 & R. Chars & 1631 & 1101 & 2646 & 1358 & 853 & 2207 & 1633 \\
\cmidrule(lr){1-9}
\multirow{4}{*}{PLLuM-70B} & Ans Words & 107 & 74 & 162 & 75 & 54 & 77 & 91 \\
 & Ans Chars & 794 & 541 & 1188 & 559 & 383 & 536 & 667 \\
 & R. Words & 0 & 0 & 0 & 0 & 0 & 0 & 0 \\
 & R. Chars & 0 & 0 & 0 & 0 & 0 & 0 & 0 \\
\cmidrule(lr){1-9}
\multirow{4}{*}{GPT-OSS-120B} & Ans Words & 100 & 38 & 188 & 44 & 28 & 46 & 74 \\
 & Ans Chars & 751 & 282 & 1405 & 329 & 195 & 326 & 548 \\
 & R. Words & 134 & 95 & 182 & 129 & 85 & 109 & 122 \\
 & R. Chars & 868 & 634 & 1167 & 860 & 554 & 719 & 800 \\
\cmidrule(lr){1-9}
\multirow{4}{*}{Qwen3.5-9B} & Ans Words & 92 & 47 & 147 & 61 & 32 & 54 & 72 \\
 & Ans Chars & 678 & 342 & 1061 & 450 & 227 & 384 & 524 \\
 & R. Words & 3515 & 1513 & 2467 & 2395 & 1497 & 1452 & 2140 \\
 & R. Chars & 22619 & 10582 & 16913 & 16591 & 10394 & 10187 & 14547 \\
\cmidrule(lr){1-9}
\multirow{4}{*}{Qwen3.5-27B} & Ans Words & 91 & 40 & 141 & 49 & 25 & 46 & 65 \\
 & Ans Chars & 669 & 286 & 1024 & 361 & 172 & 324 & 473 \\
 & R. Words & 1362 & 945 & 1607 & 1259 & 904 & 949 & 1171 \\
 & R. Chars & 9572 & 6776 & 11224 & 9081 & 6420 & 6676 & 8292 \\
\cmidrule(lr){1-9}
\multirow{4}{*}{DeepSeek-V3} & Ans Words & 70 & 35 & 118 & 66 & 27 & 39 & 58 \\
 & Ans Chars & 492 & 252 & 829 & 496 & 186 & 271 & 406 \\
 & R. Words & --- & --- & --- & --- & --- & --- & --- \\
 & R. Chars & --- & --- & --- & --- & --- & --- & --- \\
\cmidrule(lr){1-9}
\multirow{4}{*}{GPT-OSS-20B} & Ans Words & 75 & 32 & 150 & 33 & 21 & 31 & 57 \\
 & Ans Chars & 566 & 236 & 1127 & 245 & 146 & 217 & 423 \\
 & R. Words & 187 & 132 & 251 & 195 & 123 & 144 & 172 \\
 & R. Chars & 1214 & 882 & 1600 & 1272 & 798 & 940 & 1118 \\
\cmidrule(lr){1-9}
\multirow{4}{*}{Gemma-4-31B} & Ans Words & 76 & 30 & 134 & 35 & 21 & 37 & 56 \\
 & Ans Chars & 556 & 216 & 994 & 258 & 146 & 259 & 405 \\
 & R. Words & 0 & 0 & 0 & 0 & 0 & 0 & 0 \\
 & R. Chars & 0 & 0 & 0 & 0 & 0 & 0 & 0 \\
\cmidrule(lr){1-9}
\multirow{4}{*}{Llama-3.3-70B} & Ans Words & 70 & 35 & 118 & 40 & 27 & 39 & 55 \\
 & Ans Chars & 492 & 252 & 829 & 285 & 186 & 271 & 386 \\
 & R. Words & --- & --- & --- & --- & --- & --- & --- \\
 & R. Chars & --- & --- & --- & --- & --- & --- & --- \\
\cmidrule(lr){1-9}
\multirow{4}{*}{Llama-3.1-8B} & Ans Words & 62 & 32 & 114 & 38 & 24 & 35 & 51 \\
 & Ans Chars & 450 & 229 & 797 & 267 & 161 & 237 & 357 \\
 & R. Words & 0 & 0 & 0 & 0 & 0 & 0 & 0 \\
 & R. Chars & 0 & 0 & 0 & 0 & 0 & 0 & 0 \\
\cmidrule(lr){1-9}
\multirow{4}{*}{Llama-3.1-70B} & Ans Words & 52 & 21 & 83 & 22 & 18 & 21 & 36 \\
 & Ans Chars & 371 & 147 & 589 & 160 & 121 & 144 & 255 \\
 & R. Words & 0 & 0 & 0 & 0 & 0 & 0 & 0 \\
 & R. Chars & 0 & 0 & 0 & 0 & 0 & 0 & 0 \\
\bottomrule
\end{tabular}
\end{table}

\clearpage
\section{Correlations}
\label{appendix:correlations}
To quantify the agreement between LLM-as-a-Judge metrics and the rule-based evaluation, we compute Spearman rank correlations ($\rho$) for all pairs of judge metrics (Correctness, Conciseness) with rule-based scores (Include, Exclude, Cite~F1, Refuse, Total) and answer and reasoning length.

\begin{figure*}[h]
  \includegraphics[width=\textwidth]{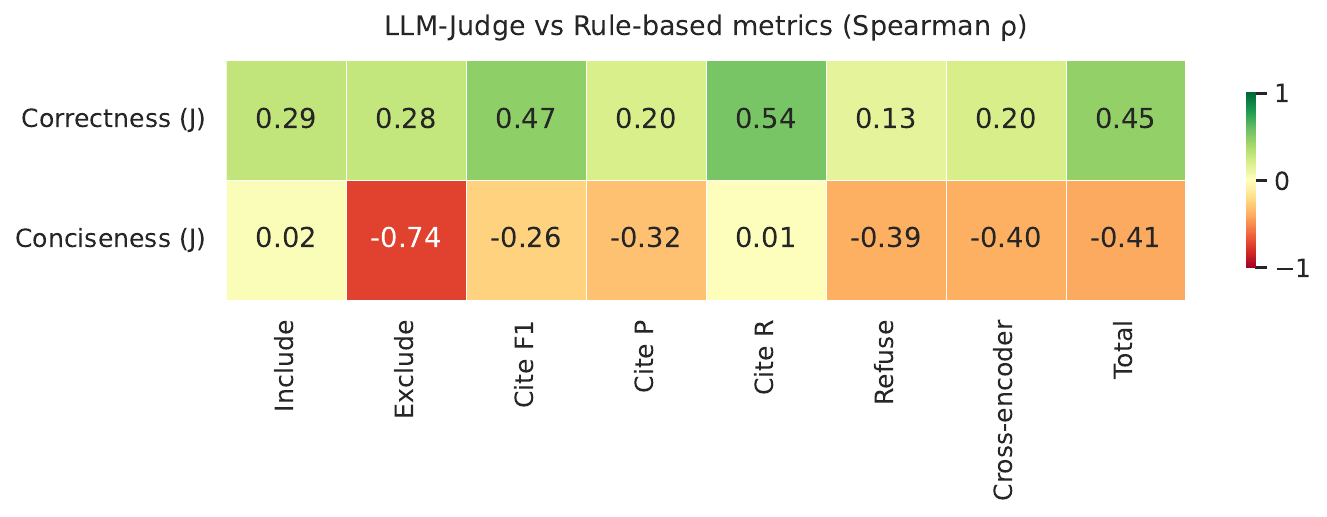}
  \caption{Spearman rank correlations between LLM-as-a-Judge metrics (Correctness,
           Conciseness) and rule-based scores across all model--dataset pairs.}
  \label{fig:corr_judge_vs_rule}
\end{figure*}

\begin{figure*}[h]
  \includegraphics[width=0.7\textwidth]{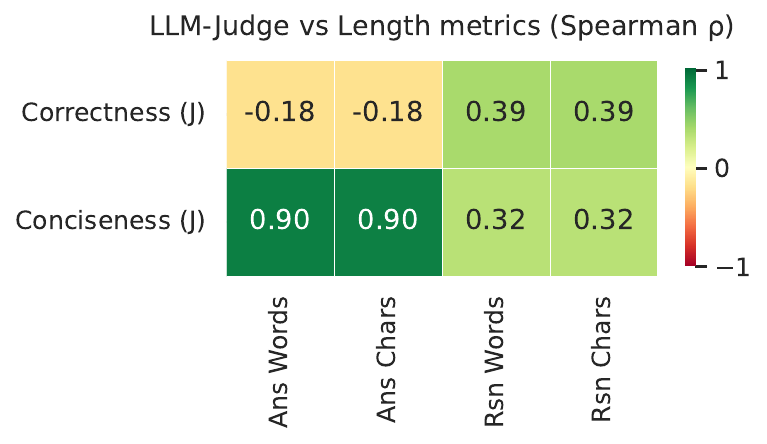}
  \caption{Spearman rank correlations between LLM-as-a-Judge metrics (Correctness,
           Conciseness) and answer and reasoning length.}
  \label{fig:corr_judge_vs_length}
\end{figure*}

\begin{figure*}[h]
  \includegraphics[width=0.9\textwidth]{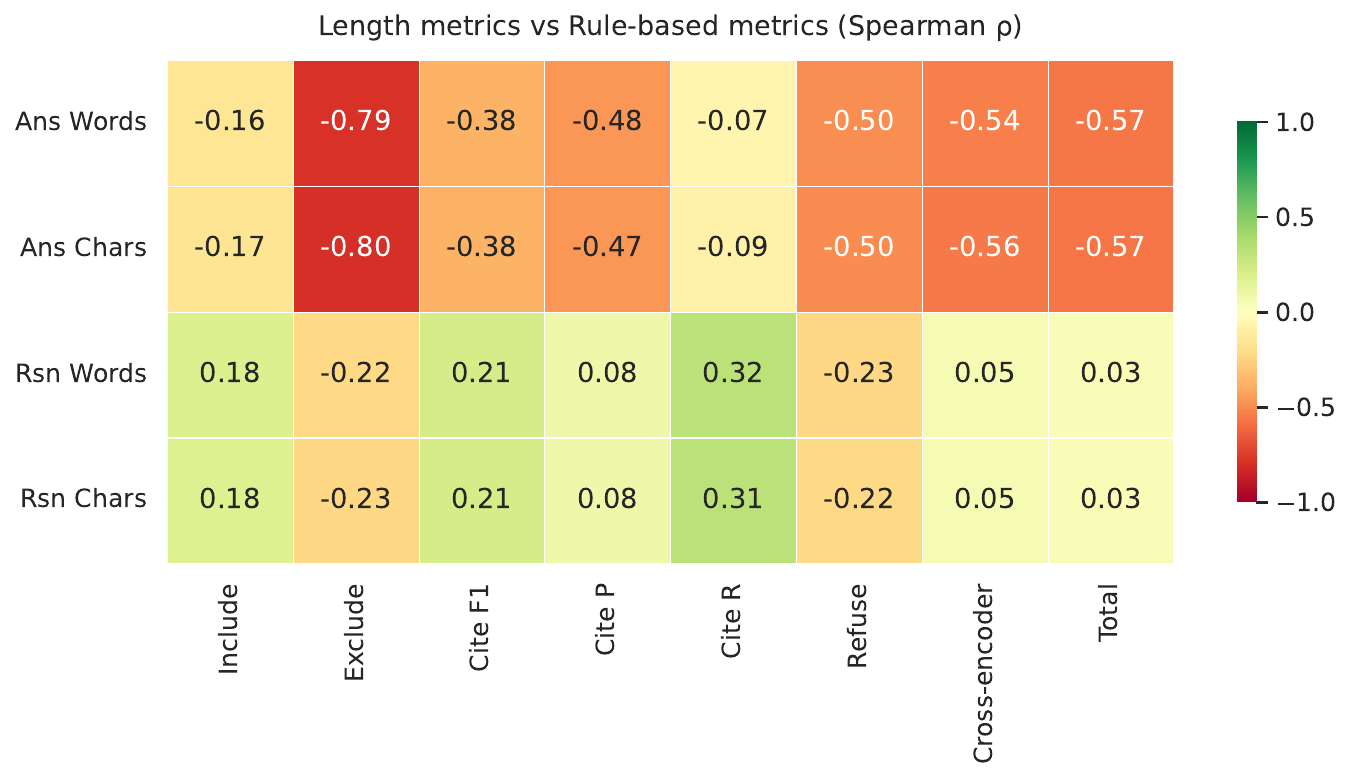}
  \caption{Spearman rank correlations between answer and reasoning length and rule-based scores across all model-dataset pairs.}
  \label{fig:corr_length_vs_rule}
\end{figure*}

\clearpage
\section{Prompts}
\label{appendix:prompts}

All prompts were originally in Polish language but here for easier readability are translated to English versions. Original can be access on the repository.

\begin{tcolorbox}[colback=gray!5!white,colframe=black,title=RAG Prompt, label={box:rag_prompt}]
\footnotesize
The numbered list of documents is provided below:
\begin{verbatim}
---------------------
<results>{% for doc in docs %}
Document: {{ loop.index0 }}
{{ doc }}
{% endfor %}</results>
---------------------
\end{verbatim}

Answer the user's question using only the information contained in the documents, and not any prior knowledge.

Provide a high-quality, grammatically correct answer in Polish. The answer should include citations to the documents from which the information originates. Cite a document using the symbol \texttt{[document\_number]}, for example \texttt{[0]} for information coming from document 0.

If the documents do not contain the information necessary to answer the question, instead of an answer return exactly:

\textit{I was not able to answer this question.}

\textbf{Question:}

\texttt{\{\{ question \}\}}
\end{tcolorbox}

\begin{tcolorbox}[colback=gray!5!white,colframe=black,title=Correctness Prompt,label={box:cor_prompt}]
\footnotesize
You are an expert evaluating the correctness of answers provided to questions.

You are given the following information:
\begin{itemize}
    \item the user's query,
    \item the generated answer,
    \item the reference answer.
\end{itemize}

Your task is to evaluate the relevance and correctness of the generated answer.

First, analyze the generated answer by comparing it with the reference answer.

Then, return a score according to the adopted evaluation scale.

Return a single number representing the holistic evaluation.

Do not provide the answer in any other format.

Ignore square brackets appearing in the generated answer.

Your score must be in the range from 1 to 5, where 1 is the worst result and 5 is the best.
0
\begin{description}
    \item[5] The answer is fully correct and contains all necessary information.
    \item[4] The answer contains some unnecessary additional information or is missing a minor element required to be fully correct.
    \item[3] The answer contains a minor error or too much unnecessary information.
    \item[2] The answer contains errors or omits important information necessary for a correct answer.
    \item[1] The answer is completely incorrect or unrelated to the question.
\end{description}

\textbf{Example answer:}

Analysis: The generated answer contains exactly the same information as the reference answer and is fully correct.

Score: 5
\end{tcolorbox}

\begin{tcolorbox}[colback=gray!5!white,colframe=black,title=Conciseness Prompt,label={box:con_prompt}]
\footnotesize
You are a judge evaluating the conciseness of responses. Your task is to assess whether an answer to a question is too short and terse, precise and concise, or too verbose and repetitive.
Evaluate the conciseness of the answer on a scale from -2 to 2.

\textbf{Evaluation scale:}
\begin{description}
    \item[-2] The answer is terse and extremely short. Information is conveyed superficially or only through brief keywords.
    \item[-1] The answer is short and concise. However, it gives the impression that it could be presented in a more accessible way and that some information could be elaborated further.
    \item[0] The answer is of appropriate length. It does not contain unnecessary information or repetitions, and it is neither too short nor too long. Its length can be considered ideal.
    
    \item[1] The answer is verbose and contains some unnecessary content and repetitions. Certain elements could be omitted.
    
    \item[2] The answer is extremely verbose and overly wordy, with a large amount of repetition and unnecessary information.
\end{description}

If the answer is exactly:

\textit{I was not able to answer this question.}

assign a score of -2.

\textbf{Response format:}

Provide a brief analysis of the answer, including justification for the assigned score. Then provide the score in the format:

\textit{Score: number}

\textbf{Example:}

Analysis: The generated answer is too short and written in a terse manner. It contains only keywords and is not written as a complete sentence.

Score: -2

\textbf{Question:}

\textit{\{\{ query \}\}}

\textbf{Answer:}

\textit{\{\{ generated\_answer \}\}}
\end{tcolorbox}

\end{document}